\documentclass[Afour,sagev,times]{sagej}
\usepackage[utf8]{inputenc}
\usepackage[T1]{fontenc}
\usepackage{moreverb,url}
\usepackage{tikz}
\usetikzlibrary{backgrounds, shapes, arrows.meta, positioning, shadows.blur, calc, shapes.geometric, fit}
\usepackage{tabularx}
\usepackage{float}
\usepackage{listings}
\usepackage{xcolor}
\usepackage{multirow}
\usepackage{seqsplit}
\usepackage{subcaption}
\usepackage{placeins}
\usepackage{chemformula}
\usepackage{dirtree}
\usepackage[colorlinks,bookmarksopen,bookmarksnumbered,citecolor=red,urlcolor=red]{hyperref}
\usepackage{orcidlink}

\lstdefinestyle{paperstyle}{
  basicstyle=\ttfamily\footnotesize,
  frame=single,
  framesep=6pt,
  breaklines=true,
  breakatwhitespace=false,
  tabsize=2,
  columns=fullflexible,
  keepspaces=true,
  showstringspaces=false,
  keywordstyle=\color{blue!70!black}\bfseries,
  stringstyle=\color{teal!70!black},
  commentstyle=\color{gray}\itshape
}
\newcommand\BibTeX{{\rmfamily B\kern-.05em \textsc{i\kern-.025em b}\kern-.08em
T\kern-.1667em\lower.7ex\hbox{E}\kern-.125emX}}
\newcommand{\col}[1]{\texttt{{#1}}}

\def\volumeyear{2016}

\begin{document}

\title{Semantic Data Management Workflows for Materials Science: Applications in Formulation Science and Synchrotron X-ray Diffraction}

\author{Van D. Tran\affilnum{1,2}, Isabella M. Giammattei\affilnum{1,2}, Prateek Dwivedi\affilnum{3}, Quynh D. Tran\affilnum{1,2}, Christoper L. Wirth\affilnum{3}, David A. Hall\affilnum{4}, Ozan Dernek\affilnum{1,2}, Neamul H. Khansur\affilnum{1,2}, Erika I. Barcelos\affilnum{1,2}, Roger H. French\affilnum{1,2,5}}

\affiliation{\affilnum{1}Department of Materials Science and Engineering, Case Western Reserve University, 10900 Euclid Avenue, Cleveland, OH 44106, USA\\
\affilnum{2}Materials Data Science for Stockpile Stewardship Center of Excellence, 10900 Euclid Avenue, Cleveland, OH 44106, USA\\
\affilnum{3}Department of Chemical and Biomolecular Engineering, Case Western Reserve University, 10900 Euclid Avenue, Cleveland, OH 44106, USA\\
\affilnum{4}Department of Materials and Henry Royce Institute, University of Manchester, M13 9PL Manchester, UK\\
\affilnum{5}Department of Computer and Data Sciences, Case Western Reserve University, 10900 Euclid Avenue, Cleveland, OH 44106, USA\\}

\runninghead{Tran, et. al.}

\corrauth{Roger H. French, Department of Materials Science and Engineering, Case Western Reserve University, 10900 Euclid Avenue, Cleveland, OH 44106, USA}

\email{roger.french@case.edu}

\begin{abstract}

    Materials science, due to its interdisciplinary nature, has a large and complex vocabulary that is highly dependent on the experimental context. 
    This is a barrier to data interoperability, reuse, and stewardship as data moves between researchers and research groups. 
    Additionally, as data-driven research becomes more commonplace, there is an increasing need for automated processing, which requires computer-readable semantics. 
    Semantic data management (SDM) practices must be used to achieve this goal. 
    To help researchers create and maintain SDM workflows, we introduce \col{FAIRlinked}, a software package that creates RDF Linked Data knowledge graphs, allowing users to FAIRifiy data and analysis metadata. 
    The package works seamlessly with MDS-Onto Ontology, an ontology created to provide semantic context to materials data, facilitating data interoperability and scientific reproducibility. 
    We apply the tools in \col{FAIRlinked} to two data sets from two applications domains of materials science, formulation science and synchrotron X-ray diffraction, demonstrating its ease of use and applicability. 
    
\end{abstract}


\maketitle

\section{Introduction}

    The increasing use of modern data-driven techniques in materials research necessitates robust data stewardship to mitigate the ``garbage in, garbage out'' problem\cite{agrawalPerspectiveMaterialsInformatics2016,rohitAdvancingMaterialsScience2024, agrawalDeepMaterialsInformatics2019, demmingMachineLearningCollaborations2019,heyTheFourthParadigm2009}. 
    Materials science research generates large volumes of heterogeneous, multimodal datasets that span a wide range of experimental techniques and application domains\cite{blaiszikDataEcosystemSupport2019, kalidindiDataScienceAndCyberinfrastructure2015, himanenData-DrivenMaterialsScience2019}. 
    Effective data stewardship requires effective metadata management, the lack of which creates barriers to data exchange, reuse, and study replication between research groups\cite{chenOpenIsNotEnough2019, starkBeforeReproducibility2018,heidornSheddingLight2008}. 
    To address the general problem of data fragmentation in science, Wilkinson et al. \cite{wilkinsonFAIRGuidingPrinciples2016a} proposed the FAIR principles to establish general guidelines for the stewardship of scientific data, which has been embraced by the materials science community\cite{brinsonCommunityActionFAIR2024, hernandezDataIntegrationFramework2024, huertaFAIRAIInterdisciplinary2023c, schefflerFAIRDataEnabling2022, tranDesigningDataCentricStudy2025, dernekPerspectiveSynchrotronData2025, yaoReasoningFrameworkKnowledge2025}. 
    
    The most common implementation of FAIR data uses linked data standards for their ability to capture complex relationships between scientific entities\cite{candelaFAIRAssessmentConundrum2024, davidwoodLinkedData2013}. 
    In materials science, knowing these relationships are critical for analysis and reuse because they encompass experimental parameters (e.g., sample processing and tool calibration), instrumental metadata (e.g., spatial and temporal resolutions), and inter-dependencies between measured quantities, structural characteristics at different spatial scales, type of material under study, specific material properties of interest, and material performance metrics. 
    In other words, linked data can lead to knowledge graphs that make explicit the Processing-Structure-Property-Performance dependencies within the data and capture the provenance of the data. 
    
    To ensure that the same linked data are interpreted in the same way in different information systems, semantic interoperability is required\cite{noyIndustry-scaleKnowledgeGraphs2019,wilkinsonFAIRGuidingPrinciples2016a}.
    Ontologies are an attractive tool for achieving the interoperability goal in many scientific fields, including materials science. 
    By describing the data with terms grounded in a formal ontology, researchers can ensure that the semantics of the data are not lost when the data are exchanged, allowing automated data retrieval and processing\cite{tranDesigningDataCentricStudy2025,dernekPerspectiveSynchrotronData2025,wilkinsonFAIRGuidingPrinciples2016a}. 
    With an ontology as the semantic backbone, scientific data that sit in silos can be transformed into linked data described by rich semantics, ready to be integrated and reused\cite{allenmangSemanticWebWorking2020}. 
    
    However, building an ontology of scientific entities from scratch is difficult because an ontology must include a taxonomy as its core structure\cite{arpBuildingOntologiesBasic2015}, which means that domain experts have to spend time manually organizing domain vocabularies into subsumption hierarchies. 
    Many materials science ontologies start from top-level ontologies such as Basic Formal Ontology (BFO), Elementary Multiperspective Material Ontology (EMMO), or Descriptive Ontology for Linguistic and Cognitive Engineering (DOLCE) as a starting point due to the highly general domain-agnostic categories they define\cite{norouziLandscapeOntologiesMaterials2024,BasicFormalOntologyWebpage,EMMO2023,borgoDOLCEDescriptiveOntology2022}. 
    For a more concrete set of concepts to work with, researchers can instead choose a mid-level ontology such as Common Core Ontologies (CCO) as a starting point \cite{jensenCommonCoreOntologies2024}. 
    
    Regardless of the foundational ontology used, the creation of ontologies and ontology-backed linked data remains a significant technical barrier for researchers. 
    The most common implementation of linked data and ontology-building is built on the suite of W3C Semantic Web standards such as RDF, RDFS, and OWL\cite{w3cowlworkinggroupOWL2Web, panResourceDescriptionFramework2009, polleresRDFSOWLReasoning2013, allenmangSemanticWebWorking2020}, which are difficult to approach for beginners. 
    Although tools like \col{MorphKGC} and \col{Virtuoso}\cite{arenas-guerreroMorphKGCScalableKnowledge2024, Virtuoso2025} offer ways to create linked data, utilizing them requires understanding of R2RML, which requires knowledge of relational databases and RDF data model\cite{dasR2RMLRDBRDF2012}, a prerequisite that researchers often lack. 
    To help overcome these technical barriers for the materials science community, we created the Materials Data Science Ontology (MDS-Onto)\cite{rajamohanMaterialsDataScience2025}, an ontology that provides formal and accessible vocabularies for materials data, and \col{FAIRlinked}\cite{tranFAIRlinkedDataFAIRification2026}, a software package that turns tabular data into linked data supported by MDS-Onto, provides an interface for working with MDS-Onto, and captures and FAIRifies the data analysis process. 
    In this paper, datasets from two different application domains will be used as examples to illustrate the utility of MDS-Onto and \col{FAIRlinked}. 
    We will first introduce a dataset from formulation science which focuses on sample processing and manufacturing, and transition to a synchrotron X-ray diffraction (XRD) dataset, where sample characterization happens. 
    This demonstrates the wide applicability of \col{FAIRlinked} and MDS-Onto for semantic data management in materials research.

\section{Semantic Materials Data with FAIRlinked and MDS-Onto}

    \subsection{MDS-Onto}
    
        MDS-Onto was developed to support the FAIRification of materials science data by providing a controlled vocabulary for a wide range of experimental contexts in materials science to advance the goal of machine-actionable materials data science\cite{rajamohanMaterialsDataScience2025}. 
        To ensure interoperability with other ontologies, MDS-Onto relies on the Basic Formal Ontology (BFO) as a top-level ontology, with Common Core Ontologies (CCO) acting as a mid-level bridge between the highly abstract BFO and the domain-specific MDS-Onto. 
    
    \subsection{FAIRlinked}
    
        To implement FAIRification of materials science data, \col{FAIRlinked} was created as a companion software package to MDS-Onto\cite{vand.tranFAIRLinkedTransformMaterials2025}. 
        It has three core purposes: serialize and de-serialize between tabular data and linked data, interface with MDS-Onto Ontology for vocabulary exploration and retrieval, and capture and FAIRify the analysis process of data. 
        By including a suite of functions to carry out these tasks, \col{FAIRlinked} reduces the barrier to entry for FAIR data practices for materials scientists, ensuring that data are reproducible, semantically interoperable and ready for data-driven research workflows. 
   
        \subsubsection{Data FAIRification}
             
            Users follow a simple workflow to FAIRify their data with \col{FAIRlinked}. 
            This workflow includes five steps that form a circular process:
            
            \begin{enumerate}
            	\item \textbf{Generate template}: The first step is to create a JSON-LD template that would contain fields for users to fill out metadata about their columns. 
                If the column label matches some term found in MDS-Onto, the metadata are imported into the template. Otherwise, the user fills out the fields themselves. 
            	\item \textbf{Provide metadata}: The user fills out the metadata fields provided by the template for terms not found in MDS-Onto. 
            	\item \textbf{Serialize data}: Once the metadata have been filled in, the user uses that template and the original tabular data to generate JSON-LDs filled with data. 
            	\item \textbf{Deserialize data}: Using \texttt{FAIRlinked}, the user can also turn their JSON-LDs back into tabular data with column metadata also stored in the dataframe. 
            	\item \textbf{Data analysis}: The user performs data analysis that generates new data columns. 
                This new data can then be written back into JSON-LDs by restarting the workflow. 
            \end{enumerate}

            \begin{figure*}
                \centering
                \includegraphics[width=0.9\linewidth]{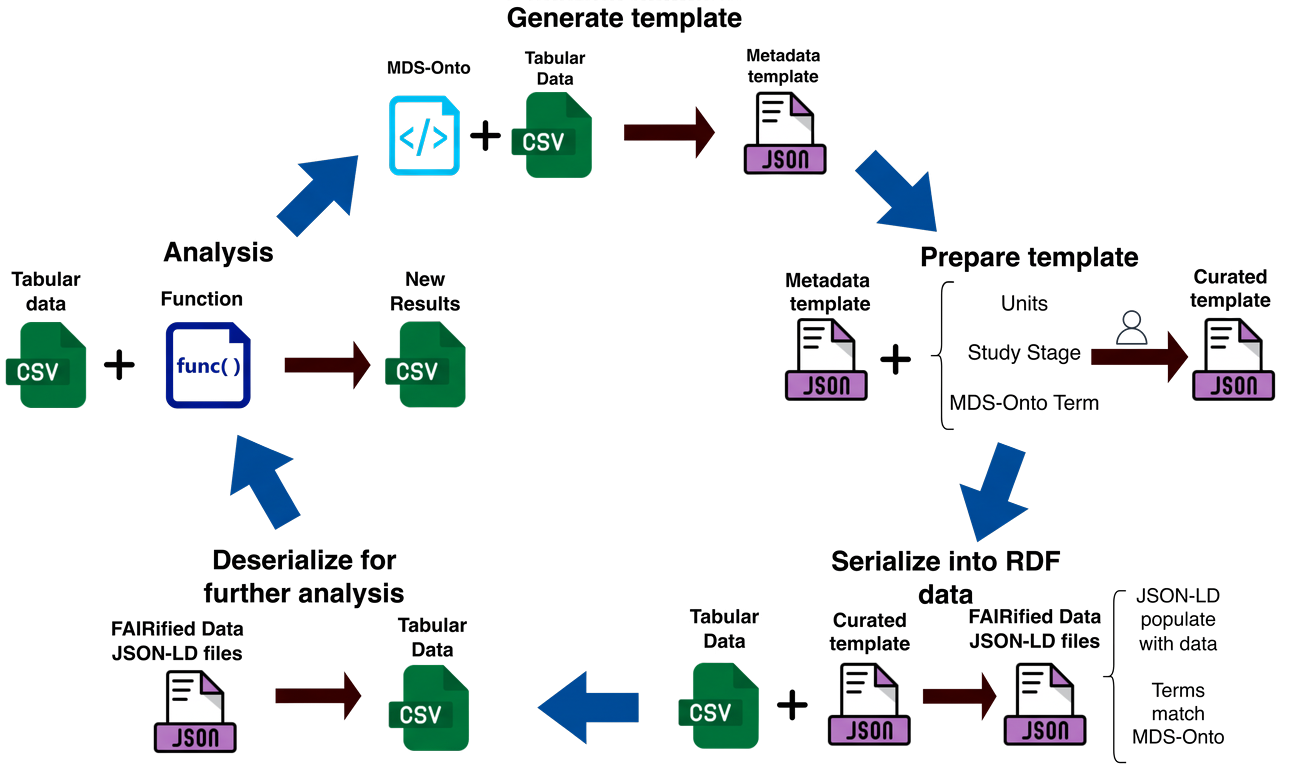}
                \caption{Workflow for data FAIRification using FAIRlinked. Figure reproduced from Tran et al.\cite{tranFAIRlinkedDataFAIRification2026} under a CC BY 4.0 license.}
                \label{fig:FAIRlinked_workflow}
            \end{figure*}
            
            The latest iteration of \col{FAIRlinked} has a modular software design structure to carry out the FAIRification workflow, consisting of three Python classes: \col{MatDatSciDf}, \col{Metadata}, and \col{DataRelationsDict}. 
            Instances of \col{Metadata} contain the metadata template as well as various methods for its manipulation. 
            Similarly, \col{DataRelationsDict} contains the relationship dictionary and various manipulation methods. 
            Instances of \col{MatDatSciDf}, the central class of the FAIRification workflow, combine the data frame, the user-selected ontology, and the manipulation of metadata into a single interface. 
            This modular software architecture allows users to easily manipulate their metadata and the semantic relationships they wish to use during the FAIRification process.

        \subsubsection{Analysis FAIRification}
        
            After data collection, analysis is performed to determine whether the data support a certain conclusion. 
            However, how data are analyzed depends on the researcher, and this is an important consideration that allows other members of the research community to validate or reproduce the conclusions of a study. 
            Thus, it is important to have a way to track how the analysis process was carried out in a study: what software, methods, and algorithms were used to determine the analysis result and the values of the parameters used to perform the analyzes. 
            By FAIRifying their analysis process, researchers ensure that their analyses are saved in a format where data and the data analysis process are linked, supporting the goal of reproducible research workflows. 
            
            To support researchers in this effort, \col{FAIRlinked} includes a wrapper function that allows users to track their analysis by recording the following metadata about the analysis process:
            
            \begin{itemize}
            	\item \textbf{Argument name}: The name of the local variable used to specify the value of an argument. 
            	\item \textbf{Type of data structure}: The analysis process often involves passing complex data structures into a function. 
                The wrapper function provided in \col{FAIRlinked} records the type of data structure and document the metadata often associated with that type (Table \ref{table:supported_structures}). 
            	\item \textbf{File events}: For better provenance, this wrapper will save the read/write events during the function run as well as the path to the files being read or modified. 
            \end{itemize}
            
            \begin{table}[ht]
            	\centering
            	\caption{Data structures supported and recorded metadata.}
            	\label{table:supported_structures}
            	\begin{tabular}{ll}
            		\toprule
            		\textbf{Data Structure} & \textbf{Recorded Metadata} \\ 
            		\midrule
            		Simple (int, float, str, bool) & Value, DataType \\ 
            		Dictionary (dict)             & Keys\\ 
            		DataFrame (pd.DataFrame)      & Column Names, Row Count\\ 
            		Array/List (np.array, list)   & Dimensionality, Size\\ 
            		Custom Objects                & Type \\ 
            		\bottomrule
            	\end{tabular}
            \end{table}

            \col{FAIRlinked} allows users to perform and save a single analysis workflow if desired. 
            However, it is more common in research workflows that multiple analyses with varying parameters are performed. 
            For this reason, users can group analyses together into an analysis group in \col{FAIRlinked}, leading to a more robust workflow for FAIRification of the data analysis process. 
            After the analyses, users can save the JSON-LDs that contain metadata about the analysis process as well as a human-readable report in a \col{.md} file. 
            This ensures that the analysis process is accessible to both machines and humans alike. 
            
\begin{figure*}[htbp]
            	\centering
            	
            \begin{tikzpicture}[
            	scale=0.9, transform shape,
            	node distance=1.8cm and 3.5cm,
            	entity/.style={
            		rectangle, draw=black, fill=gray!5, thick, 
            		minimum width=2.2cm, minimum height=0.8cm, 
            		inner sep=3pt, align=center, font=\footnotesize\ttfamily
            	},
            	instance/.style={
            		ellipse, draw=blue!70, fill=blue!5, thick, 
            		minimum width=2.8cm, inner sep=4pt, align=center, 
            		font=\footnotesize\bfseries
            	},
            	predicate/.style={
            		font=\scriptsize\itshape, color=blue!80!black
            	}
            	]

            	\node[instance] (tracker) {AnalysisTracker \\ (Analysis Instance)};
            	\node[entity, above=of tracker] (group) {AnalysisGroup};
            	\node[entity, left=of tracker] (func) {Python Function \\ Execution};
            	\node[entity, right=of tracker] (source) {Input Data / \\ Parameters};
            	\node[entity, below=of func] (imports) {Package Imports \\ (Dependencies)};
            	\node[entity, below=of source] (events) {File Events \\ (R/W)};

            	\draw[-{Stealth}] (group) -- node[left, predicate] {mds:hasAnalysisComponent} (tracker);
            	\draw[-{Stealth}] (tracker) -- node[above, predicate] {obo:BFO\_0000117} (func);
            	\draw[-{Stealth}] (tracker) -- node[above, predicate] {dcterms:source} (source);
      
            	\draw[-{Stealth}] (tracker) -- node[midway, above, sloped, predicate] {dcterms:requires} (imports);
            	\draw[-{Stealth}] (tracker) -- node[midway, above, sloped, predicate] {dcterms:provenance} (events);
            	
            \end{tikzpicture}
            	\caption{Visualization of the semantic relationships and predicates linking metadata entities to an \col{AnalysisTracker} instance.}
            	\label{fig:analysis-metadata-schema}
            \end{figure*}
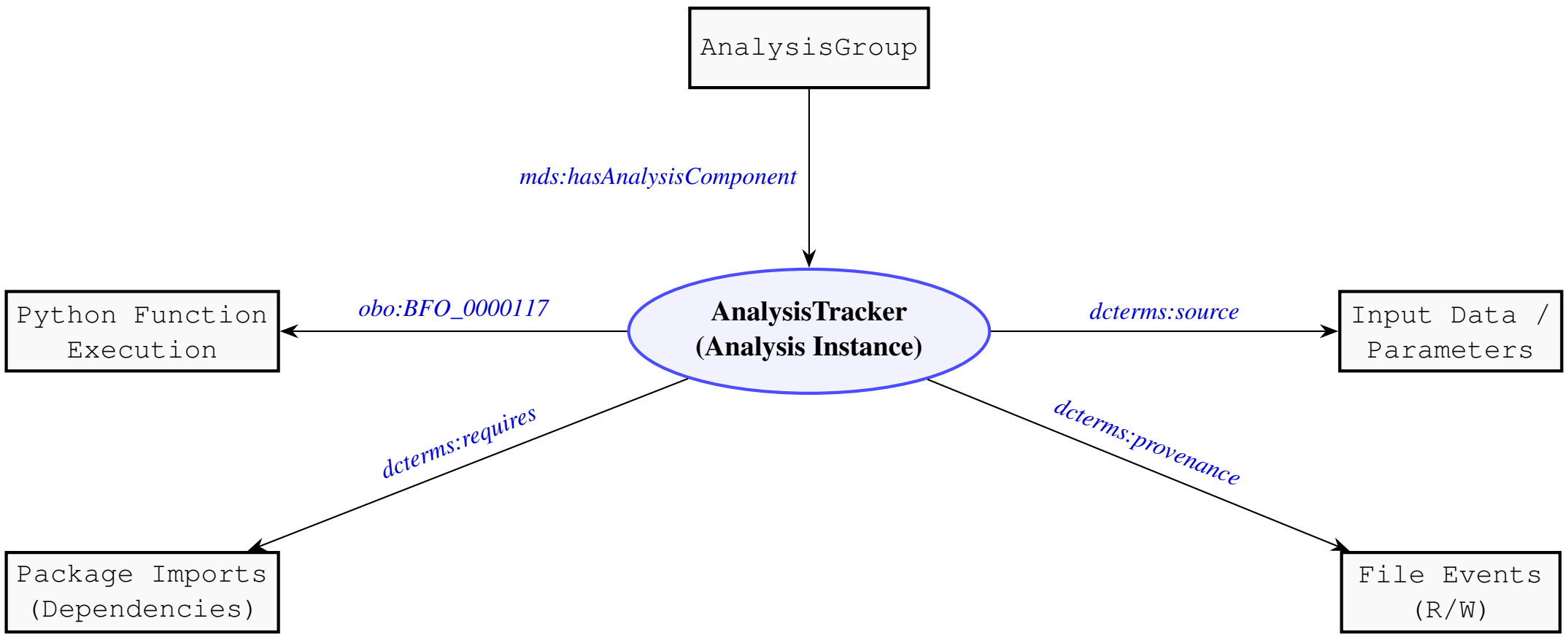

            We therefore built the analysis FAIRification pipeline by creating two Python classes, \col{AnalysisTracker} and \col{AnalysisGroup}. 
            The \col{AnalysisTracker} is the main class whose instances are responsible for tracking the metadata of function executions during the analysis process. 
            Instances of the \col{AnalysisGroup} class are intended to be a grouping of similar analysis processes or workflows whose input parameters may vary. 
            Thus, \col{AnalysisGroup} supports the export of analysis metadata of multiple analyses into a data frame for easy viewing and diagnosis of problems in the analysis processes. 
            For each \col{AnalysisTracker} instance, the metadata saved includes the metadata of the input and output of the function execution, package imports, the function execution metadata, and file events. 
            Each of these is linked to the analysis instance through a specific predicate that are relationships taken from DCMI Metadata Terms\cite{bakerLibrariesLanguagesDescription2012} or Basic Formal Ontology\cite{BasicFormalOntologyWebpage}, which is summarized in Table \ref{tab:analysis-metadata-predicates} and Figure \ref{fig:analysis-metadata-schema}. 
            An instance of a \col{AnalysisGroup} is related to its component \col{AnalysisTracker} through the custom predicate \col{mds:hasAnalysisComponent}. 
            A standard graph structure for the analysis metadata makes the resutling JSON-LDs interoperable and machine-readable.

            \begin{table*}[htbp]
            	\centering
            	\small
            	\resizebox{\textwidth}{!}{%
            		\begin{tabular}{llp{9cm}}
            			\toprule
            			\textbf{Metadata Category} & \textbf{Predicate} & \textbf{Connected Entity / Relationship} \\
            			\midrule
            			Analysis Grouping & \texttt{mds:hasAnalysisComponent} & Links an \col{AnalysisGroup} to an individual \col{AnalysisTracker}. \\
            			\midrule
            			Function Execution & \col{obo:BFO\_0000117} & Links the analysis instance to the specific Python function executed. \\
            			\midrule
            			Inputs and Outputs & \col{dcterms:source} & Connects the analysis to the source datasets or parameters used. \\
            			\midrule
            			Package Imports & \col{dcterms:requires} & Documents the library dependencies and versions (e.g., \col{pyFAI}, \col{lmfit}). \\
            			\midrule
            			File Events & \col{dcterms:provenance} & Links the tracker to file system interactions (read/write/delete). \\
            			\bottomrule
            		\end{tabular}%
            	}
            	\caption{Metadata categories and corresponding semantic predicates used for linking analysis instances. 
                The predicate \col{obo:BFO\_0000117} is the relationship labeled ``has occurrent part'' in BFO, which is the semantic relationship between a process and its sub-process.}
            	\label{tab:analysis-metadata-predicates}
            \end{table*}
            
        \subsection{Formulation Science}
                    
            The central tenet of materials science places great importance on the preparation history as a predictor of materials performance. 
            However, sample metadata are often detailed in a lab notebook or recorded in an unstructured way, making automated processing of such data difficult. 
            An important aspect of data reuse is that data points that recount the history and track the provenance of a sample be explicitly stated. 
            The introduction of \col{mds:hasStudyStage} allows for the FAIR provenance of the data derived from a sample, making explicit the history of a sample in the data. 
            By making explicit which data points entail the processing history of the samples, we have an implementation of the FAIR principles \textit{specifically for data-driven materials research}. 
            We will make a case for the importance of FAIRification of data, the utility of \col{FAIRlinked} with MDS-Onto, the study stages, and the semantic data management in materials science by using an example dataset from formulation science research. 
            
            Formulation science is an interdisciplinary field focused on engineering mixtures of ingredients and processing history to influence the properties of the final products. 
            Once processing is complete, measurements are made to understand the structure and properties of the sample for its intended use in the final product. 
            Being such an encompassing field, the domain vocabulary is similarly varied in order to describe the formulation data, the measurements performed on the formulation, processing conditions, the final sample metadata, and the measurements done on the sample. 
            A researcher working with formulation science data would benefit from an ontological approach to managing their data.
        
        \subsubsection{Data Introduction} 
        
\begin{figure*}
            \centering
            \includegraphics[width=0.9\linewidth]{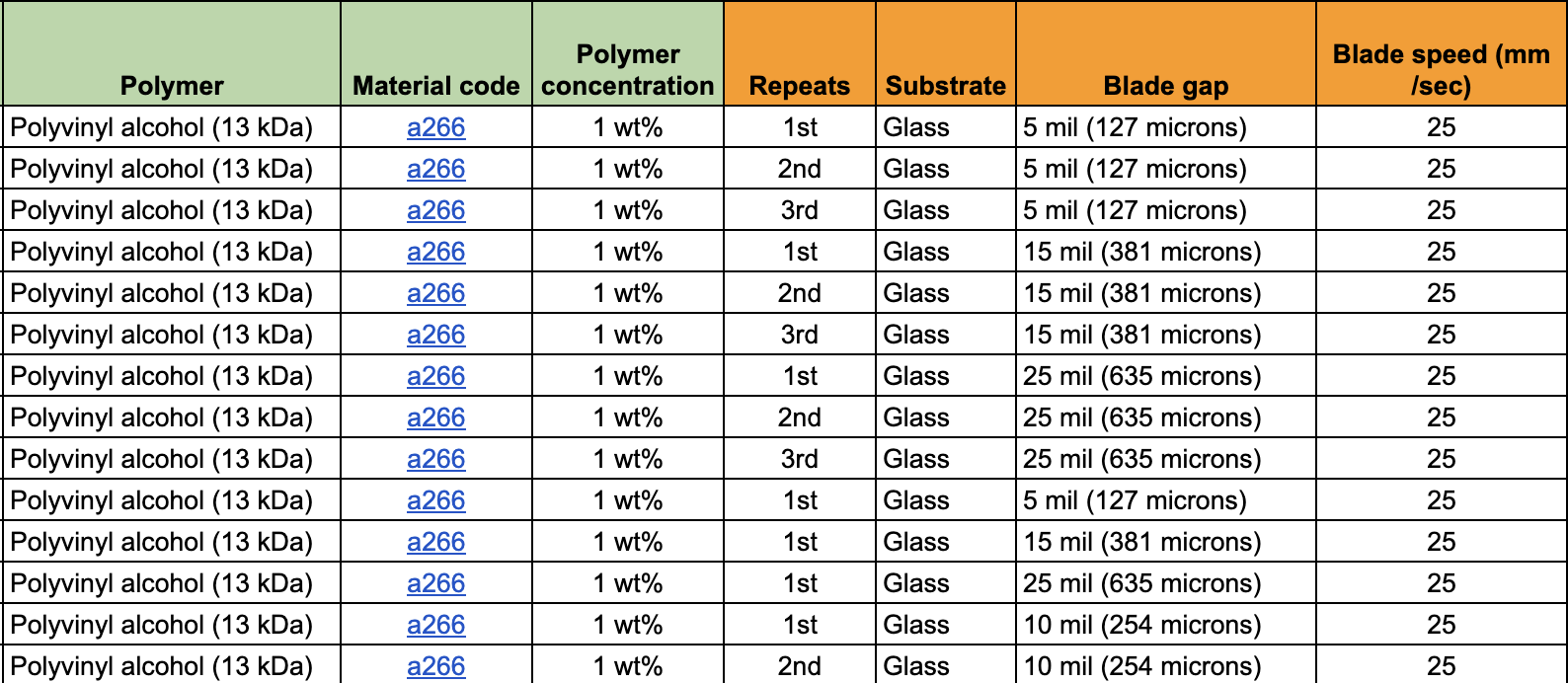}
            \caption{Formulation data snippet stored in a Google sheet}
            \label{fig:DREAMI_og_data}
        \end{figure*}

            The example data set contains data about two formulations, each with different percentages of Silica weight in an aqueous solution. 
            In addition to the composition of the mixture, the data also include information on the thin film samples created from the two formulations, their processing conditions, associated rheology measurements, and microscopy data of the thin films. 
            To make the samples, the mixtures were placed on a glass substrate, spread into a thin layer by a blade that moved across the substrate surface, and then left to dry\footnote{The details of this study will be presented in a forthcoming paper by Barcelos \textit{et al.}, "Semantically-driven Scientific Workflows with MDS-Onto: Suspension Formulation and Polymer Degradation Studies." 
            The author is a contributor to the paper but did not contribute to the study.}. 
            The data about these samples are located in a Google spreadsheet, which contains the formulation compositions, blade-coating conditions, and links to the rheology measurements of the associated formulation and microscopy data from each sample (Figure \ref{fig:DREAMI_og_data}). 
            However, data stored in this format does not contain enough metadata to understand the semantics of the terms (e.g. ``Repeats'', ``Blade gap'') used in the data. 
            An ontology was created to make the semantics of these terms explicit.

        \subsubsection{Ontology for Formulation Science in MDS-Onto}

            To FAIRify the dataset, we created an ontology for terms that pertain to the formulation and processing conditions of the thin film sample. 
            The formulation ontology contains terms that describe the concentrations of the various components of the formulation, while the materials processing ontology describes the configuration of the instrument used to perform the blade-coating. 
            This ontology is part of MDS-Onto and its details are available upon request.

        \subsubsection{FAIRification of Formulations Study}
        
            To better organize the data for FAIRification, the original spreadsheet was split into two data frames, one containing data about the two formulations and other data about the processing conditions of the different samples made from the two formulations. 
            In both data frames, each distinct formulation, sample, tool, and materials processing process is assigned an alphanumeric identifier, and the processing data frame has a column that contains the identifier of the formulation it originated from. 
            
            \col{FAIRlinked} performs row-by-row serialization, which means each row in a data frame is serialized into one JSON-LD. 
            Every row is assigned a row key generated based on user input, and every entry in a row is converted into a node in the RDF graph. 
            With \col{FAIRlinked}, users can semantically connect these nodes together using properties defined in an ontology. 
            The process starts with importing the data frame and instantiating a \col{MatDatSciDf} object which stores the data frame, a \col{Metadata} object, an ontology, and a \col{DataRelationsDict} object. 
            The \col{Metadata} object stores the metadata associated with each column in the data frame, including units, definition, the IRI of the term in the ontology, and the study stage information. 
            The \col{DataRelationsDict}, on the other hand, is a template for how nodes within the same row should be connected. 
            
            Consider the abridged data frame in Table \ref{tab:processing_data}, which shows the materials processing metadata of three samples created from the formulations, as a demonstrative example for serialization. 
            The code in Figure \ref{fig:example_usage_fair} shows the initialization and metadata viewing (Figure \ref{fig:metadata_view}). 
            If the metadata are incorrect or missing for any column, it can be updated. 
            Within each row, certain semantic relations exist between the data nodes. 
            \col{FAIRlinked} supports this via two methods: automated relations discovery from ontology or manual user input. 
            The former method relies on explicit declaration of the domains and ranges of the OWL properties defined in the ontology while the other requires users to create a Python dictionary to define how nodes should be connected. 
            The schema in Figure \ref{fig:processing_schema}, for example, is entered manually as shown in the dictionary in Figure \ref{fig:example_serialization}. Serialization is done using \col{serialize\_row()}, a method defined within the \col{MatDatSciDf} class.

            \begin{figure}
\begin{lstlisting}[language=Python]
from FAIRlinked import MatDatSciDf
import pandas as pd

sample_processing_df = pd.read_csv('data/DReamMI_thesis_data/inputs/DReaMI_MRSEC_Sample.csv')

samp_proc = MatDatSciDf(df = sample_processing_df, orcid = '0009-0008-4355-0543')

samp_proc.view_metadata()
\end{lstlisting}
            	\caption{\col{MatDatSciDf} initialization and viewing the metadata}
            	\label{fig:example_usage_fair}
            \end{figure}
            
            \begin{figure*}[ht]
            	\centering
            	\includegraphics[width=0.9\textwidth]{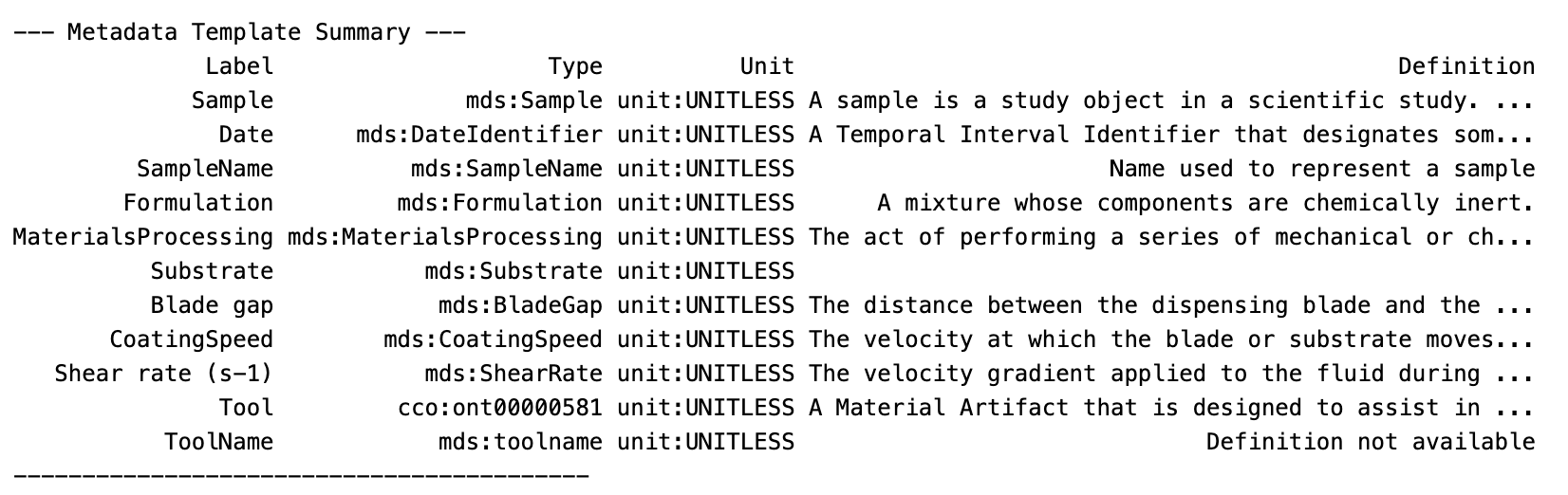}
            	\caption{View of metadata of the \col{MatDatSciDf} in Figure \ref{fig:example_usage_fair}.}
            	\label{fig:metadata_view}
            \end{figure*}
            
            Using \col{FAIRlinked}, the first row is converted into the (abridged) JSON-LD shown in Figure \ref{fig:json_minted}, where we can see the relationships defined by the schema appear. 
            Figure \ref{fig:output_tree} shows the three JSON-LDs generated, one for each row in the data.

            \begin{figure}
\begin{lstlisting}[language=Python]
from FAIRlinked import MatDatSciDf
import pandas as pd

sample_processing_df = pd.read_csv('data/DReamMI_thesis_data/inputs/DReaMI_MRSEC_Sample.csv')

samp_proc = MatDatSciDf(df = sample_processing_df, orcid = '0009-0008-4355-0543')

semantic_relations = {
'has agent' : [('MaterialsProcessing', 'Tool')],
'is input of' : [('Formulation', 'MaterialsProcessing')],
'is output of' : [('Sample', 'MaterialsProcessing')],
'is about': [('Date', 'Sample'), ('Blade gap', 'MaterialsProcessing')]
}

samp_proc.add_relations(data_relations = semantic_relations)

samp_proc.serialize_row(output_folder = 'path/to/output', row_key_cols = ['Sample'], id_cols = ['Sample', 'MaterialsProcessing', 'Formulation', 'Tool'])
\end{lstlisting}
            	\caption{Serialization with \col{FAIRlinked}}
            	\label{fig:example_serialization}
            \end{figure}

            \begin{table*}[ht]
            	\centering
            	\caption{Representative sample processing data.}
            	\label{tab:processing_data}
            	\footnotesize

            	\begin{tabularx}{0.75\textwidth}{l l X X l l}
            		\toprule
            		\textbf{Sample} & \textbf{Date} & \textbf{MaterialsProcessing} & \textbf{Formulation} & \textbf{Tool} & \textbf{Blade gap} \\ 
            		\midrule
            		sa30001 & 12/5/25 & for10001\_to90001\_sa30001 & for10001 & to90001 & 5 mil \\ 
            		sa30004 & 11/21/25 & for10001\_to90001\_sa30004 & for10001 & to90001 & 15 mil \\ 
            		sa30010 & 3/21/25 & for10001\_to90001\_sa30010 & for10002 & to90001 & 5 mil \\ 
            		\bottomrule
            	\end{tabularx}
            \end{table*}

            \begin{figure}[ht!]
            	\centering
            	\begin{minipage}{\linewidth}
            		\footnotesize
            		\dirtree{%
            			.1 /output\_serialize\_sample.
            			.2 \seqsplit{sa30004-or0009000843550543-20260305T025249Z.jsonld}.
            			.2 \seqsplit{sa30001-or0009000843550543-20260305T025249Z.jsonld}.
            			.2 \seqsplit{sa30010-or0009000843550543-20260305T025249Z.jsonld}.
            		}
            	\end{minipage}
            	\caption{Output directory tree after FAIRification of Table \ref{tab:processing_data}. Each row in the table has been FAIRified into a single JSON-LD, with the row key chosen is the sample identifier.}
            	\label{fig:output_tree}
            \end{figure}
            
            \begin{figure}[ht!]
            	\centering
            	\begin{tikzpicture}[
            		node distance=1.8cm and 1.5cm,
            		entity/.style={circle, draw, line width=0.8pt, minimum size=1.8cm, align=center, fill=orange!10, text width=1.6cm, font=\tiny},
            		rel/.style={->, >={Stealth[scale=1.0]}, font=\fontsize{5}{6}\selectfont\itshape, draw=gray!80, line width=0.6pt, align=center}
            		]

            		\node[entity, fill=blue!10] (process) {Materials\\ Processing\\ {\tiny\bfseries sa30001}};
            		\node[entity, above=of process] (form) {Formulation\\ {\tiny for10001}};
            		\node[entity, below=of process] (sample) {Sample\\ {\tiny sa30001}};
            		
            		\node[entity, left=1.2cm of process] (tool) {Tool\\ {\tiny to90001}};
            		\node[entity, right=1.2cm of process, fill=green!5] (gap) {Blade Gap\\ {\tiny 5 mil}};
            		\node[entity, left=1.2cm of sample, fill=green!5] (date) {Date\\ {\tiny 12/5/25}};

            		\draw[rel] (form) -- node[right, xshift=1pt] {cco:ont00001841\\(is input of)} (process);
            		\draw[rel] (sample) -- node[right, xshift=1pt] {cco:ont00001816\\(is output of)} (process);
            		\draw[rel] (process) -- node[above, sloped] {cco:ont00001833\\(has agent)} (tool);
            		\draw[rel] (gap) -- node[above, sloped] {cco:ont00001808\\(is about)} (process);
            		\draw[rel] (date) -- node[above, sloped] {cco:ont00001808\\(is about)} (sample);
            		
            	\end{tikzpicture}
            	\caption{Schema used to generate graph from Table \ref{tab:processing_data}.}
            	\label{fig:processing_schema}
            \end{figure}
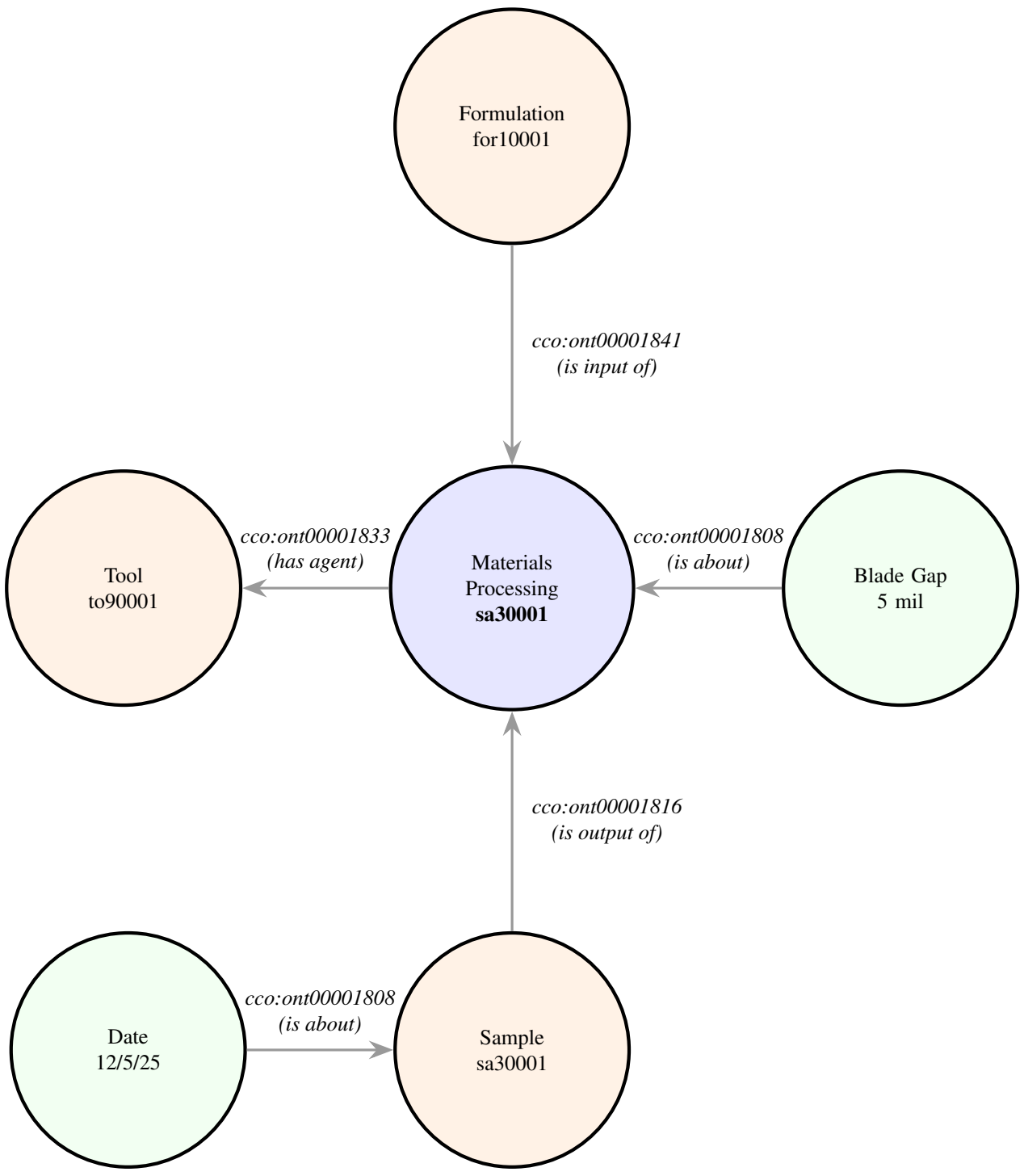
            
            \begin{figure}[ht]
\begin{lstlisting}
{
"@context": {
    "cco": "https://www.commoncoreontologies.org/",
    "mds": "https://cwrusdle.bitbucket.io/mds/",
    "qudt": "http://qudt.org/schema/qudt/"
},
"@graph": [
{
    "@id": "mds:MaterialsProcessing.for10001_to90001_sa30001",
    "@type": "mds:MaterialsProcessing",
    "cco:ont00001833": { "@id": "mds:Tool.to90001" }
},
{
    "@id": "mds:Formulation.for10001",
    "cco:ont00001841": { "@id": "mds:MaterialsProcessing.for10001_to90001_sa30001" }
},
{
    "@id": "mds:Sample.sa30001",
    "cco:ont00001816": { "@id": "mds:MaterialsProcessing.for10001_to90001_sa30001" }
},
{
    "@id": "mds:BladeGap.sa30001",
    "cco:ont00001808": { "@id": "mds:MaterialsProcessing.for10001_to90001_sa30001" },
    "qudt:value": "5 mil (127 microns)"
},
{
    "@id": "mds:DateIdentifier.sa30001",
    "cco:ont00001808": { "@id": "mds:Sample.sa30001" },
    "qudt:value": "12/5/25"
}
]
}
\end{lstlisting}
            	\caption{Abridged JSON-LD representation of the mapping schema for sample \col{sa30001}, demonstrating the semantic links between the formulations, tools, samples, and materials processing and metadata shown in Figure \ref{fig:processing_schema}. }
            	\label{fig:json_minted}
            \end{figure}

            \begin{figure}[ht]
\begin{lstlisting}
{
"@context": {
    "cco": "https://www.commoncoreontologies.org/",
    "mds": "https://cwrusdle.bitbucket.io/mds/",
    "qudt": "http://qudt.org/schema/qudt/"
},
"@graph": [
{
  "@id": "mds:ShearRate.sa30003",
  "@type": "mds:ShearRate",
  "cco:ont00001808": {
    "@id": "mds:MaterialsProcessing.for10001_to90001_sa30003"
  },
  "dcterms:license": {
    "@id": "https://spdx.org/licenses/CC0-1.0.html"
  },
  "mds:row": "sa30003",
  "prov:generatedAtTime": {
    "@type": "xsd:dateTime",
    "@value": "2026-03-05T02:52:49.780195+00:00"
  },
  "qudt:hasUnit": {
    "@id": "unit:PER-SEC"
  },
  "qudt:value": 200.0,
  "skos:altLabel": "Shear rate (s-1)",
  "skos:definition": "The velocity gradient applied to the fluid during the coating process which can affect particle alignment and viscosity",
  "skos:note": {
    "@language": "en",
    "@value": ""
  }
]
}
\end{lstlisting}
            	\caption{A minted JSON-LD focusing on the \col{ShearRate} entry. }
            	\label{fig:json_minted_expanded}
            \end{figure}
        
        \subsection{Synchrotron X-ray Diffraction}
        
            Once a sample has been made, characterization is performed to understand the structural characteristics and the resulting materials properties. 
            Synchrotron X-ray diffraction (SXRD) is considered one of the most powerful characterization techniques in materials science, providing superior high-resolution structural information compared to traditional X-ray diffraction and generating large volumes of data that must be analyzed. The analysis of XRD data comes with impediments for stewardship and provenance, however. 
            Methods and analysis parameters vary depending on the type of results desired, and the values of the chosen parameters can strongly influence the analysis outcomes. 
            Structural analysis performed using a software suite like GSAS-II\cite{tobyGSAS-II2013}, which requires selections of refinement parameters and functions that can lead to significant differences in fitting accuracies depending on the choices made\cite{Rietveld:a07067,McCusker:gl0561}. 
            Without the analysis metadata, replication challenges increases significantly. 
            To create truly automated and reproducible workflows, the analysis of data needs to be FAIR. Thus, we will illustrate how to use \col{FAIRlinked} to make the analysis process FAIR.

        \subsubsection{Data Introduction}
        
            The data set is from an \textit{in-situ} SXRD experiment designed to study the influence of mechanical compression on the electromechanical response of Bismuth Ferrite Barium Titanate (BF-BT), with chemical composition $(1-x)$\ch{BiFeO3} -- $(x)$\ch{BaTiO3}, which was performed at the I15-Extreme Condistions beamline of the Diamond Light Source in Oxfordshire, UK. 
            In this experiment, BF-BT samples of two compositions are compressed under uniaxial loading by a voltage-controlled actuator or driven by a cyclic electric field, while XRD images are taken during stress or electric field application. 
            
            The data is organized into a directory with 10 subdirectories: nine contain sequences of XRD diffractograms of the samples under study and one contains the calibration metadata. 
            Sample metadata are recorded in a \col{.docx} file in the parent directory, detailing the specific compositions of the samples, whether the sample was electrically poled, and the scattering vector directions of interest for that sample. 
            For each \col{.tif} image, there are associated \col{.nxs} capturing the  metadata of the beamline motors and \col{.tif} file. 
            The calibration data sits in a different directory, with a \col{.tif} file containing the diffractogram of the calibration sample and \col{.nxs} file storing the calibration parameters for the experiment. 
            In total, there are ~550 images with a total size of about 7 GB.

        \subsubsection{FAIRifying Analysis of Diffraction Data}
            
            The samples in the data set have compositions 0.7\ch{BiFeO3} -- 0.3\ch{BaTiO3} and 0.67\ch{BiFeO3} -- 0.33\ch{BaTiO3}, which is the regime where the Morphotropic Phase Boundary (MPB) occurs for the $(1-x)$\ch{BiFeO3} -- $(x)$\ch{BaTiO3} system\cite{weiDielectricFerroelectricPiezoelectric2013}. 
            Characterizing the electromechanical properties of ferroelectric materials in this transition zone is critical, given that the MPB yields maximal electromechanical response \cite{ahartOriginMorphotropicPhase2008}. 
            We present a simple application workflow that is relevant to the study of BF-BT at the MPB: analysis of externally applied-field dependent changes in approximate domain fraction from XRD data. 
            
            The analysis require integrating the 2-D diffractograms into 1-D diffractograms and then fitting peaks to the integrated data. 
            The packages \col{pyFAI}\cite{ashiotisFastAzimuthalIntegration2015} and \col{fabio}\cite{knudsenFabIOEasyAccess2013} were used for integration, while \col{lmfit}\cite{LmfitLeastSquaresMinimization}, \col{scipy}\cite{virtanenSciPy10Fundamental2020}, and \col{pybaselines}\cite{pybaselinesALibrary} were used for peak fitting. 

            \begin{figure*}[t]
            	\centering
            	\includegraphics[width=0.8\textwidth]{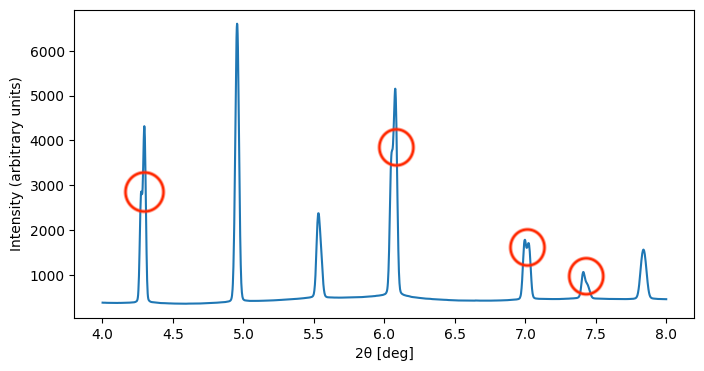}
            	\caption{XRD pattern of a 0.7\ch{BiFeO3} -- 0.3\ch{BaTiO3} sample: Appearance of peak doublets.}
            	\label{fig:ex_1d_dfif}
            \end{figure*}
            
\begin{figure*}[h]
                \centering
                \includegraphics[width=0.9\linewidth]{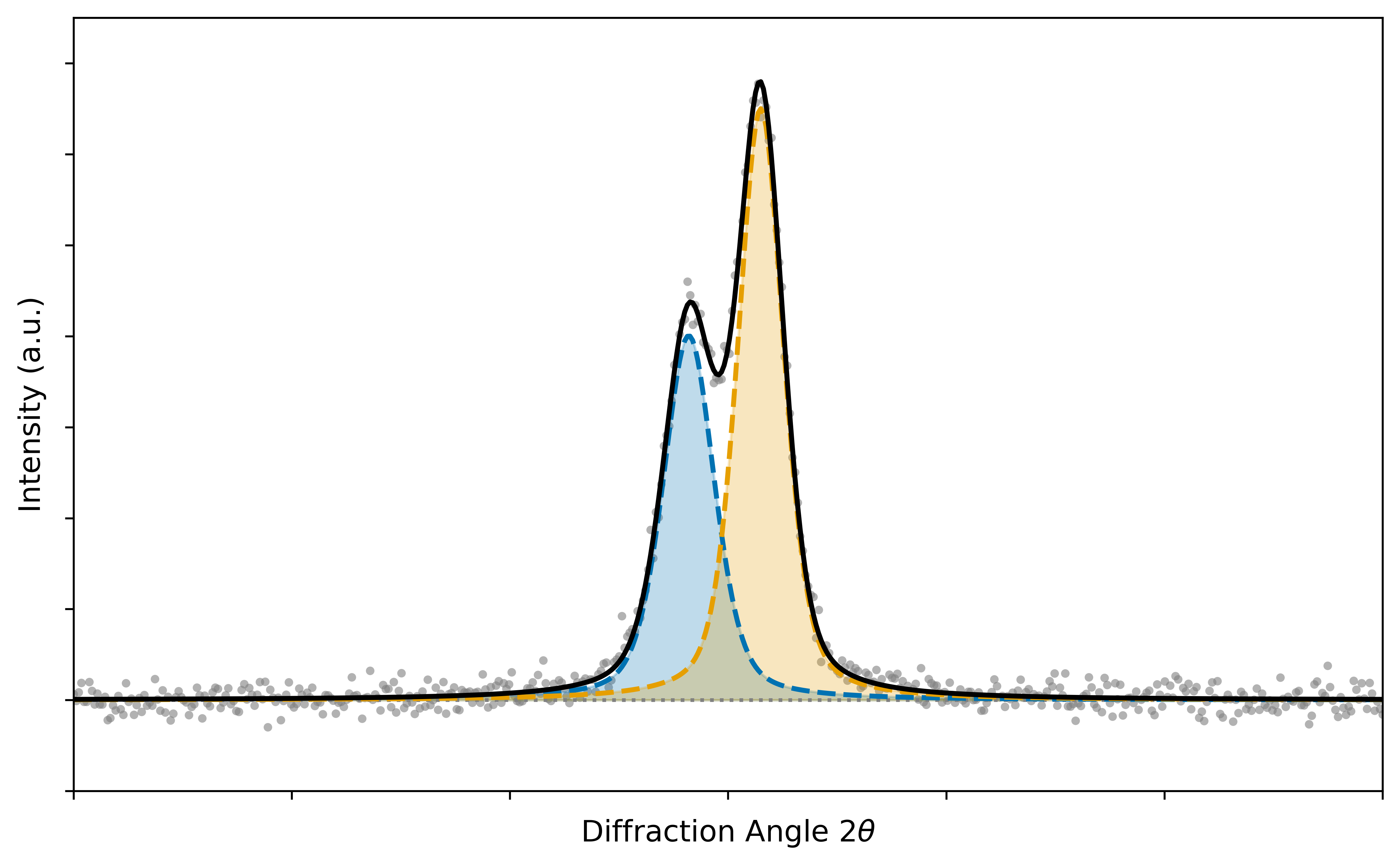}
                \caption{Integration of component peak to estimate domain orientation fraction. 
                The left and right peaks are always assumed to be associated with different ferroelectric domain orientations, which vary in intensity as a function of the loading conditions }
                \label{fig:doublet_integration}
            \end{figure*}

\begin{figure*}[htbp]
            	\centering
            	\tikzset{
            		node distance=1.3cm, 
            		every node/.style={fill=white, font=\footnotesize, align=center, inner sep=4pt},
            		track_node/.style={draw, rounded corners, line width=0.8pt},
            		provenance_label/.style={blue!70, font=\scriptsize\bfseries}
            	}
            	
            	\begin{tikzpicture}
  
            		\matrix [column sep=1.0cm, row sep=0.7cm] {
            			\node (int1) [track_node] {\texttt{integrating\_full}}; &
            			\node (int2) [track_node] {\texttt{integrating\_full}}; &
            			\node (dots_top) {$\dots$}; \\
            			
            			\node (fit1) [track_node] {\texttt{fit\_all\_peaks\_regional}}; &
            			\node (fit2) [track_node] {\texttt{fit\_all\_peaks\_regional}}; &
            			\node (dots_mid) {$\dots$}; \\
            			
            			\node (frac1) [track_node] {\texttt{calculate\_phase\_fraction}}; &
            			\node (frac2) [track_node] {\texttt{calculate\_phase\_fraction}}; &
            			\node (dots_bot) {$\dots$}; \\
            		};

            		\draw [->] (int1) -- (fit1); \draw [->] (fit1) -- (frac1);
            		\draw [->] (int2) -- (fit2); \draw [->] (fit2) -- (frac2);

            		\draw [->, thick, shorten >= 4pt, shorten <= 4pt] (frac1.east) to [out=0, in=180] (int2.west);
            		
            		\begin{scope}[on background layer]
            			\node [draw=orange!50, fill=orange!5, dashed, line width=0.6pt, 
            			fit=(int1) (frac1), inner sep=0.25cm,
            			label={[provenance_label, orange!70, yshift=1mm] AnalysisTracker\\(\texttt{filename\_0})}] (tr1) {};
            			
            			\node [draw=orange!50, fill=orange!5, dashed, line width=0.6pt, 
            			fit=(int2) (frac2), inner sep=0.25cm,
            			label={[provenance_label, orange!70, yshift=1mm] AnalysisTracker\\(\texttt{filename\_1})}] (tr2) {};
            		\end{scope}

            		\begin{scope}[on background layer]
            			\node [draw=blue!50, fill=blue!8, dotted, line width=1pt, 
            			fit=(tr1) (tr2) (dots_top) (dots_bot), 
            			inner sep=0.5cm,
            			label={[provenance_label, yshift=2mm] AnalysisGroup}] (group) {};
            		\end{scope}
            	\end{tikzpicture}
            	
            	\caption{Hierarchical provenance tracking during regional peak fitting in \texttt{FAIRlinked}. Each image frame instantiates an isolated \texttt{AnalysisTracker} to log function call provenance (\texttt{integrating\_full}, \texttt{fit\_all\_peaks\_regional}, and \texttt{calculate\_phase\_fraction}. 
                All frame trackers are scoped and orchestrated under a unified parent \texttt{AnalysisGroup}. }
            	\label{fig:doublet_phase_provenance}
            \end{figure*}
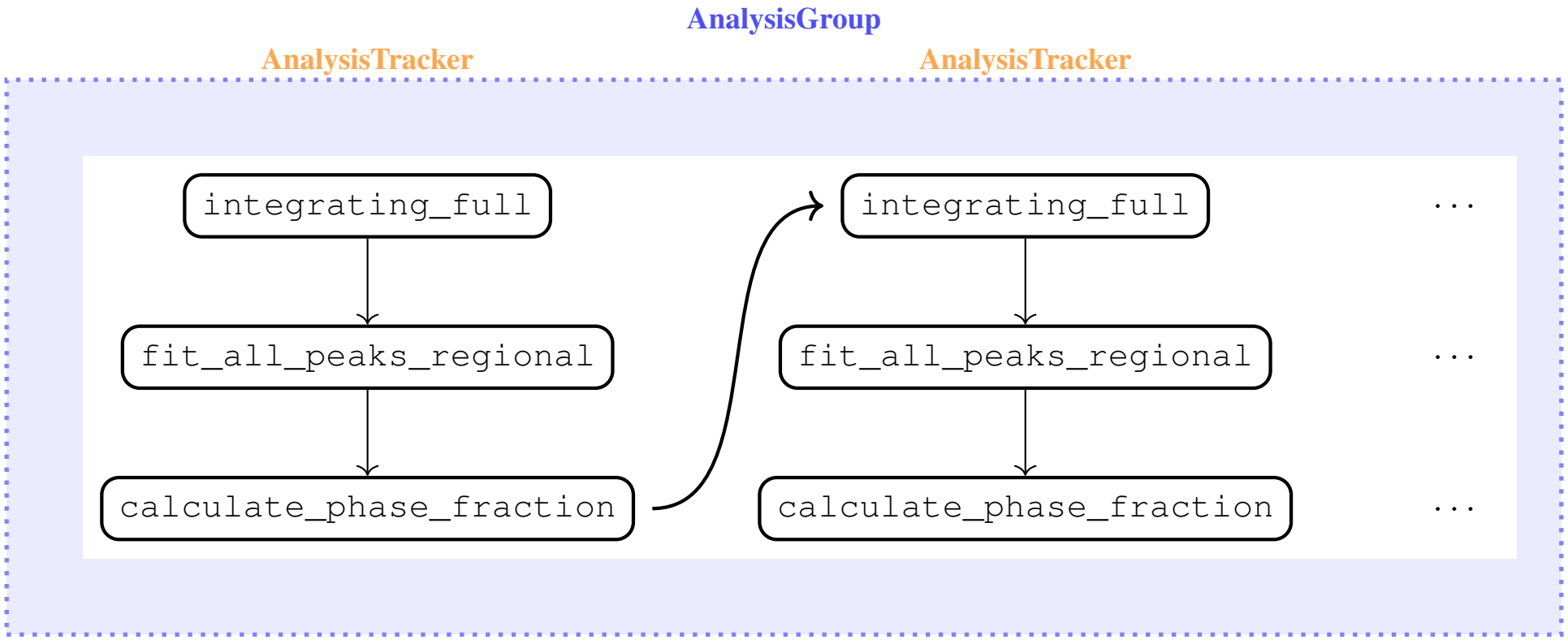

            The region in which visible peak doublets, indicative of rhombohedral crystal symmetry, appear in the 4$^\circ$ to 8$^\circ$ $2\theta$ range (See Figure \ref{fig:ex_1d_dfif}). Thus, peak fitting was done in this region for every diffraction pattern. 
            To automate the analysis process as much as possible, Savitzky-Golay\cite{savitzkySmoothingDifferentiationData1964} smoothing was done for every 1-D diffraction pattern, peak center guesses were chosen using the first derivative test, and non-peaks are eliminated by removing all $2\theta$ values in which the intensity is less than 5\% of the maximum intensity of the entire diffraction pattern. 
            For each peak or peak doublet, pseudo-Voigt\cite{thompsonRietveldRefinementDebye1987} models, which are commonly used in XRD peak fitting software such as GSAS\cite{tobyGSAS-II2013} and MAUD\cite{savilleMAUDRietveldRefinement2021}, were used to fit either one or two peaks to the data using \col{lmfit}. 
            For diffraction peaks exhibiting a doublet (Figure \ref{fig:ex_1d_dfif}), each component peak corresponds to a distinct domain orientation in the polar rhombohedral phase near to the MPB of the \ch{BiFeO3} -- \ch{BaTiO3} system\cite{xieDecodingDomainDynamics2024}. 
            We approximate the relative domain fraction by integrating the area under each component peak divided by the total doublet area (Figure \ref{fig:doublet_integration}). 
            The sequence of functions in Figure \ref{fig:doublet_phase_provenance} is executed on each image to carry out the aforementioned tasks. 
            To quantify the structural evolution across the entire image sequence, the \col{analyze\_directory\_doublets} function processes the sequence of diffraction images in each directory. 

            The FAIRification of the analysis process starts with instantiating an \col{AnalysisTracker} or \col{AnalysisGroup} (See example in Figure \ref{fig:example_fair_analysis_1}). 
            Users can define functions to be executed for their analysis and wrap the execution within \col{run\_and\_track}, methods defined for both of these classes, to record execution metadata. 
            Figures \ref{fig:example_fair_analysis_2} and \ref{fig:example_fair_analysis_3} contain example function executions with \col{AnalysisTracker} and \col{AnalysisGroup} being used to FAIRify the metadata, including wrapping the function within \col{run\_and\_track}, saving JSON-LDs and human-readable report in the path specified by the argument \col{home\_path}. 
            The resulting JSON-LD and human-readable markdown file generated from the sequence of functions in Figure \ref{fig:doublet_phase_provenance} are displayed in Figures \ref{fig:json_analysis_tracker}, \ref{fig:json_analysis_group} and \ref{fig:md_file_analysis}. 
            Due to space limitations, the exact code that defines and executes the functions and FAIRify the executions is omitted, but is available upon request.

            \begin{figure*}[t] 
              \centering

              \begin{subfigure}[t]{0.48\textwidth}
                \vspace{0pt} 
\begin{lstlisting}[language=Python, basicstyle=\ttfamily\scriptsize]
from FAIRlinked import AnalysisTracker, AnalysisGroup
from rdflib import Graph
import pandas as pd

tracker = AnalysisTracker(proj_name = 'My_project', home_path = 'example/home/path')
group_tracker = AnalysisGroup(proj_name = 'My_proj_group', home_path = 'example/home/path')
\end{lstlisting}
                \caption{\col{AnalysisTracker} and \col{AnalysisGroup} initialization}
                \label{fig:example_fair_analysis_1}
            
                \vspace{0.6em} 
\begin{lstlisting}[language=Python, basicstyle=\ttfamily\scriptsize]
from FAIRlinked import AnalysisTracker

tracker = AnalysisTracker(proj_name = 'My_project', home_path = 'example/home/path')

def calculate_modulus(load, depth):
    return (load / depth) * 0.75

tracker.run_and_track(func=calculate_modulus, load=10.5, depth=0.2)
tracker.serialize_analysis_jsonld()
tracker.save_report()
\end{lstlisting}
                \caption{\col{AnalysisTracker} instance usage example}
                \label{fig:example_fair_analysis_2}
              \end{subfigure}
              \hfill 
              \begin{subfigure}[t]{0.48\textwidth}
                \vspace{0pt} 
\begin{lstlisting}[language=Python, basicstyle=\ttfamily\scriptsize]
from FAIRlinked import AnalysisGroup

group = AnalysisGroup(proj_name="My_proj_group", home_path="example/home/path")

def my_simulation_func(temp):
    result = temp * 0.0012
    return {"lattice_parameter": result}

def my_simulation_func_2(temp):
    result = temp * 0.05
    return {"lattice_parameter": result}

# Run multiple tracked iterations
for t in [300, 400, 500]:
    tracker = AnalysisTracker(proj_name=f'Temperature_Sweep_{t}', home_path="./batch_data")
    group.run_and_track(func=my_simulation_func, temp=t, tracker=tracker)
    group.run_and_track(func=my_simulation_func_2, temp=t, tracker=tracker)

group.save_jsonld()
group.save_report()
\end{lstlisting}
                \caption{\col{AnalysisGroup} instance usage examples}
                \label{fig:example_fair_analysis_3}
              \end{subfigure}
            
              \caption{Overview of initialization and usage examples for \col{AnalysisTracker} and \col{AnalysisGroup}.}
              \label{fig:example_fair_analysis_combined}
            \end{figure*}
            
            \begin{figure*}[t] 
              \begin{subfigure}[t]{0.48\textwidth}
                \vspace{0pt}

\begin{lstlisting}
{
  "@id": "mds:runGroup322874595272033",
  "@type": "mds:AnalyticalResult",
  "dcterms:title": "BFBT_Phase_Analysis_HEM-70BF-AQ_1_Epd_1",
  "dcterms:creator": {
    "@id": "https://orcid.org/0009-0008-4355-0543"
  },
  "dcterms:date": "2026-05-25",
  "mds:hasAnalysisComponent": [
    { "@id": "mds:run894082960128941" },
    { "@id": "mds:run990933112864635" },
    { "@id": "mds:run041651740567837" }
  ]
}
\end{lstlisting}
                \caption{An \col{AnalysisGroup} (``runGroup'') instance connected to its component \col{AnalysisTracker} (``run'') instances.}
                \label{fig:json_analysis_group}
            
                \vspace{0.6em} 
\begin{lstlisting}
{
  "@id": "mds:run894082960128941",
  "@type": "mds:AnalyticalResult",
  "dcterms:creator": {
    "@id": "https://orcid.org/0000-0000-0000-0000"
  },
  "dcterms:date": "2026-05-25",
  "dcterms:source": [
    {
      "@id": "mds:image.run894082960128941",
      "@type": "mds:Image",
      "mds:argumentIdentifier": "image.run894082960128941",
      "skos:altLabel": "image",
      "mds:argumentType": "str",
      "qudt:value": "./BFBT_NHK/HEM-70BF-AQ_1_Epd_1/377311-pil3-HEM_70BF_AQ_1_Epd_1.tif",
      "mds:containerIdentifier": {
        "@id": "mds:integrating_full_activity465231555142904_run894082960128941"
      }
    }
  ],
  "dcterms:requires": [
    {
      "skos:prefLabel": "pandas",
      "dcterms:type": "Software",
      "dcterms:hasVersion": "2.3.3",
      "dcterms:identifier": "~/Git/fairlinked/.fairenv/lib/python3.10/site-packages/pandas/__init__.py",
      "dcterms:publisher": "Third Party Package",
      "@id": "mds:Software_pandas"
    }
  ]
}
\end{lstlisting}
                \caption{An \col{AnalysisTracker} instance in JSON-LD with metadata. }
                \label{fig:json_analysis_tracker}
              \end{subfigure}
              \hfill 
              \begin{subfigure}[t]{0.48\textwidth}
                \vspace{0pt} 
\begin{lstlisting}
    # Group Analysis Report: BFBT_Phase_Analysis_HEM-70BF-AQ_1_Epd_1
    **Group Analysis ID:** `runGroup322874595272033`
    **Date:** 2026-05-25 13:33:00
    
    ---
    
    ## Analysis Report: BFBT_Phase_Analysis_377311-pil3-HEM_70BF_AQ_1_Epd_1.tif
    **Analysis ID:** `run894082960128941`
    **Date:** 2026-05-25 13:28:47
    **Creator:** [0000-0000-0000-0000](https://orcid.org/0000-0000-0000-0000) (Unverified)
    
    
    ### Data Sources & Variables
    * **image** (str) = `./BFBT_NHK/HEM-70BF-AQ_1_Epd_1/377311-pil3-HEM_70BF_AQ_1_Epd_1.tif`
    * **poni_file** (str) = `~/Git/mds3-xrd-kgraph/data/test_gsas/refined_setup.poni`
    * **npt** (int) = `2000`
    * **tth_range** (tuple)
    * **mask** (ndarray) (Shape: 1679x1475)
    
    #### THIRD PARTY PACKAGES
      * **pandas**
        - Version: 2.3.3
        - Location: ~/Git/fairlinked/.fairenv/lib/python3.10/site-packages/pandas/__init__.py
\end{lstlisting}
                \caption{Snippet of Markdown report generated by \col{FAIRlinked}.}
                \label{fig:md_file_analysis}
              \end{subfigure}
            
              \caption{Output structure showing JSON-LD metadata representations (a, b) alongside the human-readable Markdown report (c).}
              \label{fig:combined_json_and_markdown_output}
            \end{figure*}

\section{Discussion}

    \subsubsection{Data FAIRification}
    Compared to the traditional tabular data format in Figure \ref{fig:DREAMI_og_data}, the RDF graph data structure in Figure \ref{fig:json_minted} explicitly declares the semantic relations between different terms present in the original data. 
    Furthermore, Figure \ref{fig:json_minted_expanded}, which expands on a specific entry in Figure \ref{fig:json_minted}, shows the metadata associated with \col{mds:ShearRate.sa30003}. 
    The definition and units of \col{ShearRate} are articulated using \col{skos:definition} and \col{qudt:hasUnit}, respectively. 
    Computer programs can thus be written in order to extract this information through the graph data structure present in RDF. 
    Clearly, RDF data clarifies the meaning and semantics of data-specific terms in a \textit{machine-readable} way that traditional data tables cannot replicate. 

    \subsubsection{Analysis FAIRification}
    For analysis results to be placed in the proper contexts, the parameters calculated, the data itself, the data from the tools used, the parameters chosen for the analysis, the function executions, and software packages used must be linked. 
    Going beyond data FAIRification, \col{FAIRlinked} also utilizes RDF to create JSON-LDs (Figure \ref{fig:combined_json_and_markdown_output}) that can track the data analysis process by recording the metadata of function executions and the software packages used, thus lowering the barrier to reproducible science and effective data stewardship by ensuring the functions used to analyze the SXRD, along with their metadata, are recorded according to FAIR standards. 
    In Figure \ref{fig:json_analysis_tracker} and \ref{fig:md_file_analysis}, we see that each \col{AnalysisGroup} is connected to its component analysis workflows via \col{mds:hasAnalysisComponent}, and each analysis workflow is connected to provenance metadata such as the researcher carrying out the analysis via \col{dcterms:creator} as well as the software packages in the environment via \col{dcterms:requires}. 
    This allows a reconstruction of the analysis process, making reproducing results more feasible.

\section{Conclusion}

    Data FAIRification via semantic data management frameworks, which ensures scientific digital assets are Findable, Accessible, Interoperable, and Reusable, establishes a foundational framework for modern, data-driven discovery by transforming raw, siloed inputs into highly structured assets. 
    When semantic data management frameworks and formal ontologies are implemented directly into the metadata to track the data lifecycle, the entire path from instrumentation to initial data collection to computational analysis is preserved. 
    Comprehensive provenance promotes scientific reproducibility, allowing independent researchers to validate or reconstruct analysis pipelines. 
    Encoding data relationships semantically by using the tools and frameworks outlined allows a machine-readable ``story'' or semantic contexts of data generation, accelerating materials research by minimizing human-intervention. 
    \col{FAIRlinked} offers materials data scientists simple tools that achieve this workflow.

\FloatBarrier

\section{Acknowledgements}
    This material is based upon research in the Materials Data Science for Stockpile Stewardship Center of Excellence (MDS$^3$-COE), and supported by the Department of Energy's National Nuclear Security Administration under Award Number(s) DE-NA0004104. D.A.H and N.H.K. acknowldege Diamond Light Source for time on beamline I-15 under proposal number CY31704-1.

\section{Data and Code Availability}

    The source code of \col{FAIRlinked} can be viewed in our \href{https://github.com/cwru-sdle/FAIRLinked}{GitHub repository}. 
    FAIRlinked (current version 0.3.3.22) is PIP installable from PyPI.org \href{https://pypi.org/project/FAIRLinked/}{Python Package Index}. 
    FAIRlinked documentation is available here \href{https://fairlinked.readthedocs.io/en/latest/}{FAIRlinked Read The Docs}.
    More detailed explanation of MDS-Onto can be found on our \href{https://cwrusdle.bitbucket.io/}{MDS-Onto Open website}. 
    The data and the code for FAIRifying the formulation science dataset and the SXRD data analysis will be shared upon request. 

\section{Author Contributions}
    V.D.T contributed to the development of \col{FAIRlinked} and MDS-Onto as well as carrying out the FAIRification and data analysis process. 
    E.I.B, Q.D.T, O.D and R.H.F provided significant guidance to the development of MDS-Onto and \col{FAIRlinked}. 
    N.H.K, D.A.H., C.W, and P.D provided the data and subject matter expertise. I.G contributed to the formulation science ontology. 
\clearpage

\bibliographystyle{SageV}

\begin{thebibliography}{10}
\providecommand{\url}[1]{\texttt{#1}}
\providecommand{\urlprefix}{URL }
\expandafter\ifx\csname urlstyle\endcsname\relax
  \providecommand{\doi}[1]{DOI:\discretionary{}{}{}#1}\else
  \providecommand{\doi}{DOI:\discretionary{}{}{}\begingroup \urlstyle{rm}\Url}\fi
\providecommand{\eprint}[2][]{\url{#2}}

\bibitem{agrawalPerspectiveMaterialsInformatics2016}
Agrawal A and Choudhary A.
\newblock Perspective: {{Materials}} informatics and big data: {{Realization}} of the ``fourth paradigm'' of science in materials science.
\newblock \emph{APL Materials} 2016; 4(5): 053208.
\newblock \doi{10.1063/1.4946894}.
\newblock \urlprefix\url{https://doi.org/10.1063/1.4946894}.

\bibitem{rohitAdvancingMaterialsScience2024}
Unni R, Zhou M, Wiecha PR et~al.
\newblock Advancing materials science through next-generation machine learning.
\newblock \emph{Current Opinion in Solid State and Materials Science} 2024; 30: 101157.
\newblock \doi{https://doi.org/10.1016/j.cossms.2024.101157}.
\newblock \urlprefix\url{https://www.sciencedirect.com/science/article/pii/S1359028624000238}.

\bibitem{agrawalDeepMaterialsInformatics2019}
Agrawal A and Choudhary A.
\newblock Deep materials informatics: {{Applications}} of deep learning in materials science.
\newblock \emph{MRS Communications} 2019; 9(3): 779--792.
\newblock \doi{10.1557/mrc.2019.73}.
\newblock \urlprefix\url{https://doi.org/10.1557/mrc.2019.73}.

\bibitem{demmingMachineLearningCollaborations2019}
Demming A.
\newblock Machine {L}earning {C}ollaborations {A}ccelerate {M}aterials {D}iscovery.
\newblock Physics World, 2019.
\newblock \urlprefix\url{https://physicsworld.com/a/machine-learning-collaborations-accelerate-materials-discovery/}.

\bibitem{heyTheFourthParadigm2009}
Hey T, Tansley S, Tolle K et~al.
\newblock \emph{The Fourth Paradigm: Data-Intensive Scientific Discovery}.
\newblock Microsoft Research, 2009.
\newblock ISBN 978-0-9825442-0-4.
\newblock \urlprefix\url{https://www.microsoft.com/en-us/research/publication/fourth-paradigm-data-intensive-scientific-discovery/}.

\bibitem{blaiszikDataEcosystemSupport2019}
Blaiszik B, Ward L, Schwarting M et~al.
\newblock A data ecosystem to support machine learning in materials science.
\newblock \emph{MRS Communications} 2019; 9: 1125--1133.
\newblock \doi{10.1557/mrc.2019.118}.
\newblock \urlprefix\url{https://link.springer.com/article/10.1557/mrc.2019.118}.

\bibitem{kalidindiDataScienceAndCyberinfrastructure2015}
Kalidindi SR.
\newblock Data science and cyberinfrastructure: critical enablers for accelerated development of hierarchical materials.
\newblock \emph{International Materials Reviews} 2015; 60(3): 150--168.
\newblock \doi{10.1179/1743280414Y.0000000043}.
\newblock \urlprefix\url{https://doi.org/10.1179/1743280414Y.0000000043}.
\newblock \eprint{https://doi.org/10.1179/1743280414Y.0000000043}.

\bibitem{himanenData-DrivenMaterialsScience2019}
Himanen L, Geurts A, Foster AS et~al.
\newblock Data-driven materials science: Status, challenges, and perspectives.
\newblock \emph{Advanced Science} 2019; 6(21): 1900808.
\newblock \doi{https://doi.org/10.1002/advs.201900808}.
\newblock \urlprefix\url{https://advanced.onlinelibrary.wiley.com/doi/abs/10.1002/advs.201900808}.
\newblock \eprint{https://advanced.onlinelibrary.wiley.com/doi/pdf/10.1002/advs.201900808}.

\bibitem{chenOpenIsNotEnough2019}
Chen X, Dallmeier-Tiessen S, Dasler R et~al.
\newblock Open is {N}ot {E}nough.
\newblock \emph{Nature {P}hysics} 2019; 15(2): 113--119.
\newblock \doi{10.1038/s41567-018-0342-2}.

\bibitem{starkBeforeReproducibility2018}
Stark PB.
\newblock Before reproducibility must come preproducibility.
\newblock \emph{Nature} 2018; 557(7707): 613.
\newblock \doi{10.1038/d41586-018-05256-0}.
\newblock \urlprefix\url{https://www.nature.com/articles/d41586-018-05256-0}.

\bibitem{heidornSheddingLight2008}
Heidorn PB.
\newblock Shedding {L}ight on the {D}ark {D}ata in the {L}ong {T}ail of {S}cience.
\newblock \emph{Library {T}rends} 2008; 57(2): 280--299.
\newblock \doi{10.1353/lib.0.0036}.
\newblock \urlprefix\url{https://doi.org/10.1353/lib.0.0036}.

\bibitem{wilkinsonFAIRGuidingPrinciples2016a}
Wilkinson MD, Dumontier M, Aalbersberg IJ et~al.
\newblock The {{FAIR Guiding Principles}} for scientific data management and stewardship.
\newblock \emph{Scientific Data} 2016; 3(1).
\newblock \doi{10.1038/sdata.2016.18}.
\newblock \urlprefix\url{https://www.nature.com/articles/sdata201618}.

\bibitem{brinsonCommunityActionFAIR2024}
Brinson LC, Bartolo LM, Blaiszik B et~al.
\newblock Community action on {{FAIR}} data will fuel a revolution in materials research.
\newblock \emph{MRS Bulletin} 2024; 49(1): 12--16.
\newblock \doi{10.1557/s43577-023-00498-4}.
\newblock \urlprefix\url{https://doi.org/10.1557/s43577-023-00498-4}.

\bibitem{hernandezDataIntegrationFramework2024}
Hernandez KJ, Barcelos EI, Jimenez JC et~al.
\newblock A data integration framework of additive manufacturing based on {{FAIR}} principles.
\newblock \emph{MRS Advances} 2024; 9(10): 844--851.
\newblock \doi{10.1557/s43580-024-00874-5}.
\newblock \urlprefix\url{https://doi.org/10.1557/s43580-024-00874-5}.

\bibitem{huertaFAIRAIInterdisciplinary2023c}
Huerta EA, Blaiszik B, Brinson LC et~al.
\newblock {{FAIR}} for {{AI}}: {{An}} interdisciplinary and international community building perspective.
\newblock \emph{Scientific Data} 2023; 10(1): 487.
\newblock \doi{10.1038/s41597-023-02298-6}.
\newblock \urlprefix\url{https://doi.org/10.1038/s41597-023-02298-6}.

\bibitem{schefflerFAIRDataEnabling2022}
Scheffler M, Aeschlimann M, Albrecht M et~al.
\newblock {{FAIR}} data enabling new horizons for materials research.
\newblock \emph{Nature} 2022; 604(7907): 635--642.
\newblock \doi{10.1038/s41586-022-04501-x}.
\newblock \urlprefix\url{https://www.nature.com/articles/s41586-022-04501-x}.

\bibitem{tranDesigningDataCentricStudy2025}
Tran QD, Barcelos EI and Bruckman LS.
\newblock Designing {{Data-Centric Study Protocols Guided}} by {{FAIR Principles}}.
\newblock \emph{Interdisciplinary Information Sciences} 2025; 31(1): 75--82.
\newblock \doi{10.4036/iis.2025.A.07}.
\newblock \urlprefix\url{https://www.jstage.jst.go.jp/article/iis/31/1/31_2025.A.07/_article}.

\bibitem{dernekPerspectiveSynchrotronData2025}
Dernek O, Mehdi R, Yue W et~al.
\newblock A {{Perspective}} on {{Synchrotron Data Science}}.
\newblock \emph{Interdisciplinary Information Sciences} 2025; 31(1): 83--88.
\newblock \doi{10.4036/iis.2025.A.08}.
\newblock \urlprefix\url{https://www.jstage.jst.go.jp/article/iis/31/1/31_2025.A.08/_article}.

\bibitem{yaoReasoningFrameworkKnowledge2025}
Yao AD, Tran VD, Caldwell HW et~al.
\newblock A {{Reasoning Framework}} for {{Knowledge Learning}} in {{Photovoltaics Degradation Science Studies}}.
\newblock In \emph{2025 {{IEEE}} 53rd {{Photovoltaic Specialists Conference}} ({{PVSC}})}. pp. 1050--1052.
\newblock \doi{10.1109/PVSC59419.2025.11133115}.
\newblock \urlprefix\url{https://ieeexplore.ieee.org/abstract/document/11133115}.

\bibitem{candelaFAIRAssessmentConundrum2024}
Candela L, Mangione D and Pavone G.
\newblock The {{FAIR Assessment Conundrum}}: {{Reflections}} on {{Tools}} and {{Metrics}}.
\newblock \emph{Data Science Journal} 2024; 23: 33.
\newblock \doi{10.5334/dsj-2024-033}.
\newblock \urlprefix\url{https://datascience.codata.org/articles/10.5334/dsj-2024-033}.

\bibitem{davidwoodLinkedData2013}
{David Wood}, {Marsha Zaidman}, {Luke Ruth} et~al.
\newblock \emph{Linked {{Data}}}.
\newblock Manning Publications.
\newblock ISBN 978-1-61729-039-8.
\newblock \urlprefix\url{https://www.manning.com/books/linked-data}.

\bibitem{noyIndustry-scaleKnowledgeGraphs2019}
Noy N, Gao Y, Jain A et~al.
\newblock Industry-scale knowledge graphs: lessons and challenges.
\newblock \emph{Commun ACM} 2019; 62(8): 36--43.
\newblock \doi{10.1145/3331166}.
\newblock \urlprefix\url{https://doi.org/10.1145/3331166}.

\bibitem{allenmangSemanticWebWorking2020}
Allenmang D, Hendler J and Gandon F.
\newblock \emph{Semantic {{Web}} for the {{Working Ontologist}}: {{Effective Modeling}} for {{Linked Data}}, {{RDFS}}, and {{OWL}}}.
\newblock 3rd ed. Association for Computing Machinery, 2020.
\newblock ISBN 978-1-4503-7614-3.

\bibitem{arpBuildingOntologiesBasic2015}
Arp R, Smith B and Spear AD.
\newblock \emph{Building {{Ontologies}} with {{Basic Formal Ontology}}}.
\newblock MIT Press, 2015.
\newblock ISBN 978-0-262-32958-3.
\newblock \urlprefix\url{https://direct.mit.edu/books/monograph/4044/Building-Ontologies-with-Basic-Formal-Ontology}.

\bibitem{norouziLandscapeOntologiesMaterials2024}
Norouzi E, Waitelonis J and Sack H.
\newblock The landscape of ontologies in materials science and engineering: A survey and evaluation.
\newblock \urlprefix\url{https://ceur-ws.org/Vol-3760/paper3.pdf}.

\bibitem{BasicFormalOntologyWebpage}
Basic {{Formal Ontology}} ({{BFO}}) {\textbar} {{Home}}.
\newblock \urlprefix\url{https://basic-formal-ontology.org/}.

\bibitem{EMMO2023}
{European Materials Modelling Council}.
\newblock The {E}lementary {M}ultiperspective {M}aterial {O}ntology ({EMMO}).
\newblock \url{https://emmo-repo.github.io/}, 2023.

\bibitem{borgoDOLCEDescriptiveOntology2022}
Borgo S, Ferrario R, Gangemi A et~al.
\newblock {{DOLCE}}: {{A Descriptive Ontology}} for {{Linguistic}} and {{Cognitive Engineering}}.
\newblock \emph{Applied Ontology} 2022; 17(1): 45--69.
\newblock \doi{10.3233/AO-210259}.
\newblock \urlprefix\url{http://arxiv.org/abs/2308.01597}.
\newblock \eprint{2308.01597}.

\bibitem{jensenCommonCoreOntologies2024}
Jensen M, Colle GD, Kindya S et~al.
\newblock The {{Common Core Ontologies}}, 2024.
\newblock \doi{10.48550/arXiv.2404.17758}.
\newblock \urlprefix\url{http://arxiv.org/abs/2404.17758}.
\newblock \eprint{2404.17758}.

\bibitem{w3cowlworkinggroupOWL2Web}
{W3C OWL Working Group}.
\newblock {{OWL}} 2 {{Web Ontology Language Document Overview}} ({{Second Edition}}).
\newblock \urlprefix\url{https://www.w3.org/TR/owl2-overview/}.

\bibitem{panResourceDescriptionFramework2009}
Pan JZ.
\newblock Resource {{Description Framework}}.
\newblock In Staab S and Studer R (eds.) \emph{Handbook on {{Ontologies}}}. Berlin, Heidelberg: Springer Berlin Heidelberg.
\newblock ISBN 978-3-540-70999-2 978-3-540-92673-3, 2009.
\newblock pp. 71--90.
\newblock \doi{10.1007/978-3-540-92673-3_3}.
\newblock \urlprefix\url{http://link.springer.com/10.1007/978-3-540-92673-3_3}.

\bibitem{polleresRDFSOWLReasoning2013}
Polleres A, Hogan A, Delbru R et~al.
\newblock {{RDFS}} and {{OWL Reasoning}} for {{Linked Data}}.
\newblock In Rudolph S, Gottlob G, Horrocks I et~al. (eds.) \emph{Reasoning {{Web}}. {{Semantic Technologies}} for {{Intelligent Data Access}}: 9th {{International Summer School}} 2013, {{Mannheim}}, {{Germany}}, {{July}} 30 -- {{August}} 2, 2013. {{Proceedings}}}. Berlin, Heidelberg: Springer.
\newblock ISBN 978-3-642-39784-4, 2013.
\newblock pp. 91--149.
\newblock \doi{10.1007/978-3-642-39784-4_2}.
\newblock \urlprefix\url{https://doi.org/10.1007/978-3-642-39784-4_2}.

\bibitem{arenas-guerreroMorphKGCScalableKnowledge2024}
{Arenas-Guerrero} J, {Chaves-Fraga} D, Toledo J et~al.
\newblock Morph-{{KGC}}: {{Scalable}} knowledge graph materialization with mapping partitions.
\newblock \emph{Semantic Web} 2024; 15(1): 1--20.
\newblock \doi{10.3233/SW-223135}.
\newblock \urlprefix\url{https://journals.sagepub.com/action/showAbstract}.

\bibitem{Virtuoso2025}
Virtuoso.
\newblock OpenLink Software, 2025.
\newblock \urlprefix\url{https://vos.openlinksw.com/owiki/wiki/VOS}.

\bibitem{dasR2RMLRDBRDF2012}
Das S, Sundara S and Cyganiak R.
\newblock {{R2RML}}: {{RDB}} to {{RDF Mapping Language}}, 2012.
\newblock \urlprefix\url{https://www.w3.org/TR/r2rml/}.

\bibitem{rajamohanMaterialsDataScience2025}
Rajamohan BP, Bradley ACH, Tran VD et~al.
\newblock Materials {{Data Science Ontology}}({{MDS-Onto}}): {{Unifying Domain Knowledge}} in {{Materials}} and {{Applied Data Science}}.
\newblock \emph{Scientific Data} 2025; 12: 628.
\newblock \doi{10.1038/s41597-025-04938-5}.
\newblock \urlprefix\url{https://www.nature.com/articles/s41597-025-04938-5}.

\bibitem{tranFAIRlinkedDataFAIRification2026}
Tran VD, Lee B, Lamba R et~al.
\newblock {{FAIRlinked}}: {{Data FAIRification Tools}} for {{Materials Data Science}}.
\newblock \emph{Journal of Open Source Software} 2026; 11(122): 9628.
\newblock \doi{10.21105/joss.09628}.
\newblock \urlprefix\url{https://joss.theoj.org/papers/10.21105/joss.09628}.

\bibitem{vand.tranFAIRLinkedTransformMaterials2025}
{Van D Tran}, {Priyan Rajamohan}, {Ritika Lamba} et~al.
\newblock {{FAIRLinked}}: {{Transform}} materials research data into {{FAIR-compliant RDF Data}}.
\newblock SDLE Res. Cntr, Case Western Reserve University, 2025.
\newblock \urlprefix\url{https://pypi.org/project/FAIRLinked/}.

\bibitem{bakerLibrariesLanguagesDescription2012}
Baker T.
\newblock Libraries, languages of description, and linked data: A {{Dublin Core}} perspective.
\newblock \emph{Library Hi Tech} 2012; 30(1): 116--133.
\newblock \doi{10.1108/07378831211213256}.
\newblock \urlprefix\url{https://doi.org/10.1108/07378831211213256}.

\bibitem{tobyGSAS-II2013}
Toby BH and Von~Dreele RB.
\newblock {GSAS-II}: the genesis of a modern open-source all purpose crystallography software package.
\newblock \emph{Journal of Applied Crystallography} 2013; 46(2): 544--549.
\newblock \doi{https://doi.org/10.1107/S0021889813003531}.
\newblock \urlprefix\url{https://onlinelibrary.wiley.com/doi/abs/10.1107/S0021889813003531}.

\bibitem{Rietveld:a07067}
Rietveld HM.
\newblock {A profile refinement method for nuclear and magnetic structures}.
\newblock \emph{Journal of Applied Crystallography} 1969; 2(2): 65--71.
\newblock \doi{10.1107/S0021889869006558}.
\newblock \urlprefix\url{https://doi.org/10.1107/S0021889869006558}.

\bibitem{McCusker:gl0561}
McCusker LB, Von~Dreele RB, Cox DE et~al.
\newblock {Rietveld refinement guidelines}.
\newblock \emph{Journal of Applied Crystallography} 1999; 32(1): 36--50.
\newblock \doi{10.1107/S0021889898009856}.
\newblock \urlprefix\url{https://doi.org/10.1107/S0021889898009856}.

\bibitem{weiDielectricFerroelectricPiezoelectric2013}
Wei Y, Wang X, Zhu J et~al.
\newblock Dielectric, {{Ferroelectric}}, and {{Piezoelectric Properties}} of {{BiFeO3}}--{{BaTiO3 Ceramics}}.
\newblock \emph{Journal of the American Ceramic Society} 2013; 96(10): 3163--3168.
\newblock \doi{10.1111/jace.12475}.
\newblock \urlprefix\url{https://doi.org/10.1111/jace.12475}.

\bibitem{ahartOriginMorphotropicPhase2008}
Ahart M, Somayazulu M, Cohen RE et~al.
\newblock Origin of morphotropic phase boundaries in ferroelectrics.
\newblock \emph{Nature} 2008; 451(7178): 545--548.
\newblock \doi{10.1038/nature06459}.
\newblock \urlprefix\url{https://doi.org/10.1038/nature06459}.

\bibitem{ashiotisFastAzimuthalIntegration2015}
Ashiotis G, Deschildre A, Nawaz Z et~al.
\newblock The fast azimuthal integration {{Python}} library: {{pyFAI}}.
\newblock \emph{Journal of Applied Crystallography} 2015; 48(2): 510--519.
\newblock \doi{10.1107/S1600576715004306}.
\newblock \urlprefix\url{//scripts.iucr.org/cgi-bin/paper?fv5028}.

\bibitem{knudsenFabIOEasyAccess2013}
Knudsen EB, Sorensen HO, Wright JP et~al.
\newblock {{FabIO}}: Easy access to two-dimensional {{X-ray}} detector images in {{Python}}.
\newblock \emph{Journal of Applied Crystallography} 2013; 46(2): 537--539.
\newblock \urlprefix\url{https://doi.org/10.1107/S0021889813000150}.

\bibitem{LmfitLeastSquaresMinimization}
Lmfit: {{Least-Squares Minimization}} with {{Bounds}} and {{Constraints}}.
\newblock LMFit Development Team.
\newblock \urlprefix\url{https://pypi.org/project/lmfit/}.

\bibitem{virtanenSciPy10Fundamental2020}
Virtanen P, Gommers R, Oliphant TE et~al.
\newblock {{SciPy}} 1.0: Fundamental algorithms for scientific computing in {{Python}}.
\newblock \emph{Nature Methods} 2020; 17(3): 261--272.
\newblock \doi{10.1038/s41592-019-0686-2}.

\bibitem{pybaselinesALibrary}
Erb D.
\newblock pybaselines: A library of algorithms for the baseline correction of experimental data.
\newblock \urlprefix\url{https://pypi.org/project/pybaselines/}.

\bibitem{savitzkySmoothingDifferentiationData1964}
Savitzky {\relax Abraham} and Golay MJE.
\newblock Smoothing and {{Differentiation}} of {{Data}} by {{Simplified Least Squares Procedures}}.
\newblock \emph{Analytical Chemistry} 1964; 36(8): 1627--1639.
\newblock \doi{10.1021/ac60214a047}.
\newblock \urlprefix\url{https://doi.org/10.1021/ac60214a047}.

\bibitem{thompsonRietveldRefinementDebye1987}
Thompson P, Cox DE and Hastings JB.
\newblock Rietveld refinement of {{Debye}}--{{Scherrer}} synchrotron {{X-ray}} data from {{Al2O3}}.
\newblock \emph{Journal of Applied Crystallography} 1987; 20(2): 79--83.
\newblock \doi{10.1107/S0021889887087090}.
\newblock \urlprefix\url{//scripts.iucr.org/cgi-bin/paper?a27720}.

\bibitem{savilleMAUDRietveldRefinement2021}
Saville AI, Creuziger A, Mitchell EB et~al.
\newblock {{MAUD Rietveld Refinement Software}} for {{Neutron Diffraction Texture Studies}} of {{Single-}} and {{Dual-Phase Materials}}.
\newblock \emph{Integrating Materials and Manufacturing Innovation} 2021; 10(3): 461--487.
\newblock \doi{10.1007/s40192-021-00224-5}.
\newblock \urlprefix\url{https://doi.org/10.1007/s40192-021-00224-5}.

\bibitem{xieDecodingDomainDynamics2024}
Xie L, Khansur NH, Mo M et~al.
\newblock Decoding the domain dynamics of polycrystalline 0.{{7BiFeO3}}--0.{{3BaTiO3}}.
\newblock \emph{Journal of Materials Chemistry C} 2024; 12(32): 12304--12316.
\newblock \doi{10.1039/D4TC01199F}.
\newblock \urlprefix\url{http://dx.doi.org/10.1039/D4TC01199F}.

\end{thebibliography}

\end{document}